\documentclass[11pt,a4paper]{article}

\usepackage[utf8]{inputenc}
\usepackage[T1]{fontenc}
\usepackage{amsmath,amssymb,amsthm,amsfonts}
\usepackage{mathtools}
\usepackage{stmaryrd} 
\usepackage{geometry}
\usepackage{hyperref}
\usepackage{enumitem}

\theoremstyle{definition}
\newtheorem{definition}{Definition}[section]
\newtheorem{remark}[definition]{Remark}

\theoremstyle{plain}
\newtheorem{proposition}[definition]{Proposition}
\newtheorem{theorem}[definition]{Theorem}
\newtheorem{corollary}[definition]{Corollary}

\newcommand{\Q}{\mathfrak{Q}}
\newcommand{\qc}{\mathrm{qc}}
\newcommand{\tauqc}{\tau_{\mathrm{qc}}}
\newcommand{\RePart}{\operatorname{Re}}
\newcommand{\ssing}[1]{\llbracket #1 \rrbracket}

\title{Non-Hausdorff Topologies for Quantum Non-Individuality: Clouds and Quasi-Sets}
\author{{Décio Krause} \\ {\small Graduate Course in Logic and Metaphysics} \\ {\small Federal University of Rio de Janeiro} \\ {\small\texttt{deciokrause@gmail.com}} \\ {\small Orcid: 0000-0003-0463-2796}}
\date{\today}

\begin{document}
\maketitle

\begin{abstract}
Standard mathematical models of physical systems rely almost universally on Hausdorff ($T_2$) topological spaces, which formalize the classical intuition that distinct entities can be isolated within disjoint open neighbourhoods ($U \cap V = \emptyset$). In quantum mechanics, however, indistinguishable particles, entangled states, and delocalized wave packets behave less like sharply localized corpuscles and more like overlapping, inseparable ``clouds.'' While \textit{Quasi-Set Theory ($\Q$)} successfully captures the lack of numerical identity ($x = y$) among quantum micro-objects ($m$-atoms) via a primitive relation of indiscernibility ($x \equiv y$) and quasi-cardinality ($\qc$), its topological foundations remain largely unexplored. In this paper, we argue that modelling quantum non-individuality and inseparability requires moving below the $T_2$ separation threshold without collapsing into trivial indiscrete spaces. We introduce a \textit{quasi-cofinite topology ($\tauqc$)} natively defined on an infinite pure quasi-set $X$, where open sets are those whose complements possess finite quasi-cardinality ($\qc(X \setminus U) < \aleph_0$). We prove that $(X, \tauqc)$ is quasi-hyperconnected and strictly non-Hausdorff: any two non-empty open clouds enveloping disjoint excitations necessarily overlap, reflecting the irreducible interference cross-terms of quantum superpositions that vanish only \emph{FAPP} (For All Practical Purposes). Furthermore, at the level of indiscernible $m$-atoms, $(X, \tauqc)$ fails $T_0$ (violating the topological Principle of Identity of Indiscernibles), while closed sub-quasi-sets of finite quasi-cardinality---with strong singletons ($\qc = 1$) as minimal units---provide a natural representation for localized, countable detection events without reintroducing classical particle identity.
\end{abstract}


\section{Introduction} 

Classical physics rests upon a deeply ingrained metaphysical and mathematical assumption: that physical objects are genuine individuals endowed with well-defined identity conditions and clear spatial boundaries.\footnote{In a general setting, by an \textit{individual} we understand a \textit{one} that can be \textit{re-identified} as such in different contexts. Mathematically, we say that they obey the Standard Theory of Identity (STI) of classical logic.} In standard mathematical physics, this classical intuition is quietly encoded in the choice of topology. Whether modelling particles in three-dimensional Euclidean space or states on a classical phase space, one almost universally assumes the underlying topological space to be \textit{Hausdorff ($T_2$)}. Topologically, the $T_2$ separation axiom guarantees that any two distinct points $x \neq y$ can be isolated within disjoint open neighbourhoods $U \cap V = \emptyset$. Physically, this translates into the principle of spatial separability and impenetrability: distinct entities can, in principle, be enclosed within non-overlapping regions of detection or localization.

Quantum mechanics fundamentally undermines this picture. As Schrödinger famously observed, elementary particles of the same kind appear to lack numerical identity---they are \emph{non-individuals} \cite{schrodinger1952,weyl1949}. Furthermore, phenomena such as quantum entanglement, wave-packet spreading, and the Bose-Einstein condensation of indistinguishable bosons suggest that quantum systems are not sharply localized corpuscles, but rather delocalized, overlapping ``clouds'' of probability and field excitations. Consider a two-component quantum superposition $\psi = \psi_1 + \psi_2$. The resulting probability density $|\psi|^2 = |\psi_1|^2 + |\psi_2|^2 + 2\RePart(\psi_1^*\psi_2)$ contains an irreducible interference cross-term that cannot be eliminated except \emph{FAPP} (For All Practical Purposes), to borrow John Bell's celebrated expression \cite{bell1990}. Consequently, when considered together as a single quantum system, the components $\psi_1$ and $\psi_2$ can never be strictly ``separated'' into isolated spatial or operational regions. In short, the quantum domain exhibits a profound \textit{failure of $T_2$ separability}.

Historically, the logical and foundational literature on quantum non-individuality---most notably the Received View developed by French and Krause---has focused on stripping classical set theory of Leibniz's Principle of Identity of Indiscernibles (PII) and standard identity ($x = y$). This program culminated in \textit{Quasi-Set Theory ($\Q$)} \cite{krause1992,french2006}, a formal framework containing $m$-atoms (micro-objects) to which the concept of identity does not apply, governed instead by a weaker relation of indiscernibility ($x \equiv y$) and a primitive notion of \emph{quasi-cardinality} ($\qc$). However, while the set-theoretic and algebraic structures of $\Q$ have been extensively explored, the \textit{topological dimension} of quantum non-individuality remains largely uncharted.

If one attempts to equip a quasi-set with a topology by respecting the possible indistinguishability of its elements, a rich interplay between lower separation axioms emerges. In classical point-set topology, the weakest separation axiom, $T_0$ (Kolmogorov), serves as a topological formulation of Leibniz's PII: two points are topologically distinguishable if and only if there is an open set containing one without the other. Thus, modelling quantum non-individuality topologically points toward \textit{non-$T_0$} structures where indiscernible quanta share all open neighbourhoods. At the same time, modelling quantum non-locality and persistent interference requires \textit{non-$T_2$} structures where open clouds inevitably overlap ($U \cap V \neq \emptyset$). To capture both features without collapsing into the trivial indiscrete topology, we must investigate \textit{non-Hausdorff topologies} built natively over quasi-sets.

In this paper, we propose a topological formalization of ''quantum clouds'' by adapting the \textit{cofinite (finite-complement) topology} \cite{willard2004,steen1995} to the language of quasi-set theory. By defining open sets on an infinite pure quasi-set $X$ as those whose complements possess finite quasi-cardinality ($\qc(X \setminus U) < \aleph_0$), we obtain a space $(X, \tauqc)$ that is quasi-hyperconnected and strictly non-Hausdorff: no two non-empty open neighbourhoods can ever be disjoint. Crucially, this construction avoids degenerating into trivial indiscreteness. Instead, it yields a dual ontology: at the micro-level of indiscernible $m$-atoms, $(X, \tauqc)$ is strictly non-$T_0$ (preserving quantum non-individuality), while at the level of finite sub-quasi-sets, it distinguishes countable, localized detection events (represented by closed sub-quasi-sets of finite quasi-cardinality, generated by strong singletons) embedded within an inseparable, non-$T_2$ quantum ``cloud.''

The remainder of this paper is structured as follows. In Section \ref{sec:preliminaries}, we review the essentials of quasi-set theory $\Q$---including \textit{strong singletons}---and examine why classical $T_2$ separation fails to capture quantum non-locality, interference, and indistinguishability. In Section \ref{sec:formal}, we formally define the quasi-cofinite topology $\tauqc$ and quantum clouds in $\Q$, proving the non-Hausdorff (hyperconnected) properties of $(X, \tauqc)$ without appealing to identity. In Section \ref{sec:interpretation}, we develop the physical and metaphysical interpretation of ``clouds'' as open neighbourhoods and finite excitations as closed sets, comparing our approach to algebraic geometry (the Zariski topology) and point-free topology. Finally, Section \ref{sec:conclusion} offers concluding remarks and outlines avenues for extending non-Hausdorff quasi-topologies to Fock spaces and quantum field theory.

\section{Quasi-Set Theory and the Limits of Hausdorff Separation}
\label{sec:preliminaries}

\subsection{Essentials of Quasi-Set Theory ($\Q$)}

Standard set theories---such as Zermelo--Fraenkel with Choice (ZFC), or Zermelo-Fraenkel with Atoms (\textit{Urelemente}), ZFU or ZFA---are built upon classical first-order logic with identity. Consequently, every element $x$ of a set $A$ is an individual: it obeys the reflexive law $x = x$, and for any two elements $x, y$, either $x = y$ or $x \neq y$.\footnote{For a look at STI--the Standard Theory of Identity--see \cite[\S 6.3]{french2006}.} As French and Krause argue \cite{french2006}, this formal architecture is ill-suited for representing quantum systems composed of indistinguishable particles, where permutations of identical quanta yield no physically distinct states and labels carry no ontological weight.

\textit{Quasi-Set Theory ($\Q$)} \cite{krause1992,french2006,barholkra2027} overcomes this limitation by restricting the applicability of identity. Following standard $\Q$-notation, square brackets $[ \;\ldots, \;\ldots ]$ are used for quasi-set abstraction, whereas curly braces $\{ \;\ldots, \;\ldots \}$ are reserved strictly for classical sets--in the theory, some qsets are copies of sets in ZFA. The domain of $\Q$ is partitioned into three sorts of entities:

\begin{enumerate}
\item \textit{$m$-atoms} (micro-objects): Entities intended to represent quantum objects. Expressions of the form $x = y$ or $x \neq y$ are \emph{not well-formed formulas} when $x$ or $y$ are $m$-atoms.
\item \textit{$M$-atoms} (macro-objects): Classical \emph{Urelemente} (Zermelo's terminology \cite{zermelo1908}) to which standard identity applies.
\item \textit{Quasi-sets (q-sets, or qsets):} Collections built from $m$-atoms, $M$-atoms, and other quasi-sets. Those q-sets containing no $m$-atoms in their transitive closure are isomorphic to standard ZFU sets (the ``classical part'' of $\Q$), whereas q-sets composed exclusively of $m$-atoms are called \textit{pure quasi-sets}.
\end{enumerate}

In place of identity, $\Q$ introduces a primitive binary relation of \textit{indiscernibility}, denoted $x \equiv y$, which satisfies the axioms of an equivalence relation (reflexivity, symmetry, and transitivity) across the entire domain, but is not a congruence relative to $\in$; this means that if $x \in y$ and $x' \equiv x$, we cannot infer that $x' \in y$; of course, even if two electrons are indistinguishable, we cannot say that both belong to the valence orbital of a neutral lithium atom. For $M$-atoms and classical sets, indiscernibility collapses into standard identity ($x \equiv y \leftrightarrow x = y$). For $m$-atoms, however, $x \equiv y$ expresses physical and qualitative indistinguishability without implying numerical identity.

Because $m$-atoms cannot be individually counted via bijections to ordinals---as defining a bijection requires ordered pairs $\langle x, y \rangle$, which in turn presuppose identity---$\Q$ incorporates a primitive unary function $\qc(X)$, called the \textit{quasi-cardinality} of $X$, guided by suitable axioms, which assigns to every finite or infinite quasi-set a cardinal number from the classical part of the theory. Crucially, $\qc$ satisfies standard cardinal arithmetic (such as $\qc(X \cup Y) \le \qc(X) + \qc(Y)$, with equality when $X \cap Y = \emptyset$) and the \textit{Weak Extensionality Axiom} (WEA): two quasi-sets $X$ and $Y$ are indiscernible ($X \equiv Y$) if they contain the same quasi-quantity of indiscernible elements of each kind, reflecting things like H$_2$SO$_4$ $\equiv$ H$_2$SO$_4$. Thus, a pure quasi-set $X$ with $\qc(X) = n$ represents an aggregate of $n$ indistinguishable quanta without committing to their individual identity.

In particular, since classical singletons $\{x\}$ cannot be formed via identity for $m$-atoms, $\Q$ employs the notion of \emph{strong singletons} \cite{french2006,wajch2023,krausewajch2025}: for any $m$-atom $x$, a strong singleton $\ssing{x}$ is a sub-quasi-set of the indiscernibility class of $x$ satisfying $\qc(\ssing{x}) = 1$.\footnote{Really, the strong singleton of an element $x \in z$, termed $\ssing{x}_z$ takes only those indiscernible from $x$ that belong to $z$, so avoiding $\ssing{x}$ to be a \textit{proper quasi-class}; see \cite{frekra2010}. Notwithstanding, here we use the notation $\ssing{x}$ to simplify the writing.} 

As Krause and Wajch \cite{krausewajch2025} demonstrate, $\Q$ admits models in which a strong singleton with $\qc(\ssing{x}) = 1$  even contains more than one indistinguishable $m$-atom, underscoring that unit quasi-cardinality does not entail classical individuality. Whenever $x \equiv y$, Weak Extensionality ensures that their strong singletons are likewise indiscernible ($\ssing{x} \equiv \ssing{y}$), providing the exact identity-free counterpart to classical topological points.

\subsection{Why Classical $T_2$ Separation Fails: Indiscernibility and Interference}

To build a topology over a collection of physical entities, one must specify which sub-collections count as ``open'' neighbourhoods and which separation axioms the resulting space satisfies. In standard point-set topology \cite{willard2004}, the hierarchy of lower separation axioms is ordered by increasing strength ($T_2 \implies T_1 \implies T_0$):

\begin{itemize}
\item \textit{$T_0$ (Kolmogorov):} For any two distinct points $x \neq y$, there exists an open set $U$ containing one point and not the other.
\item \textit{$T_1$ (Fr'echet):} For any two distinct points $x \neq y$, there exist open sets $U$ and $V$ such that $x \in U \setminus V$ and $y \in V \setminus U$ (equivalently, every singleton ${x}$ is closed).
\item \textit{$T_2$ (Hausdorff):} For any two distinct points $x \neq y$, there exist \emph{disjoint} open neighbourhoods $U$ and $V$ ($x \in U$, $y \in V$, and $U \cap V = \emptyset$).
\end{itemize}
Philosophically, $T_0$ and $T_2$ correspond directly to two distinct metaphysical principles that break down in quantum mechanics:

\begin{enumerate}
\item \textit{Failure of $T_0$ and Quantum Non-Individuality (PII):} In a classical set-theoretic setting, $T_0$ is the topological counterpart of Leibniz's Principle of Identity of Indiscernibles (PII): two entities sharing every open neighbourhood (topological property) must be numerically identical. When identical quantum particles (such as two electrons in a symmetrised state) are modelled as $m$-atoms in a pure quasi-set, the premise $x \neq y$ is syntactically ill-formed, and permutations of indiscernible $m$-atoms ($x \equiv y$) leave all physical observables invariant. Hence, no physically meaningful open neighbourhood can contain $x$ without containing $y$, necessitating a \textit{non-$T_0$} structure at the level of indiscernible $m$-atoms.
\item \textit{Failure of $T_2$ and Irreducible Quantum Interference (\emph{FAPP}):} While $T_0$ concerns distinguishability by properties, the Hausdorff ($T_2$) axiom demands \emph{spatial or operational isolation} via disjoint open neighbourhoods ($U \cap V = \emptyset$). Consider a quantum system described by a coherent superposition $\psi = \psi_1 + \psi_2$. The probability density is given by
\begin{equation}
|\psi|^2 = |\psi_1|^2 + |\psi_2|^2 + 2\RePart(\psi_1^* \psi_2).
\end{equation}

As Bell emphasised \cite{bell1990}, the cross-term $2\RePart(\psi_1^* \psi_2)$ does not vanish fundamentally; it can only be neglected \emph{FAPP} (For All Practical Purposes) when decoherence or macroscopic coarse-graining suppresses phase coherence. Topologically, if $U_1$ and $U_2$ represent the open clouds enveloping the components $\psi_1$ and $\psi_2$, the persistent interference term implies that $U_1 \cap U_2 \neq \emptyset$. Even when finite measurement outcomes can be counted, the underlying open regions cannot be decoupled into disjoint neighbourhoods. Thus, quantum holism requires a \textit{non-$T_2$} topology.
\end{enumerate}

Abandoning $T_2$ (and $T_0$ at the level of indiscernible $m$-atoms) does not force us into the trivial \textit{indiscrete quasi-topology} ($\tau = [\emptyset, X]$). By adapting the cofinite topology to $\Q$, we obtain an intermediate regime that simultaneously violates $T_0$ for indiscernible $m$-atoms and violates $T_2$ via hyperconnected open clouds, while preserving a quasi-$T_1$ structure for finite, disjoint aggregates.

\section{The Quasi-Cofinite Topology $\tauqc$ in $\Q$}
\label{sec:formal}

To formalize a non-Hausdorff topology natively within $\Q$, every set-theoretic operation must be defined without invoking standard identity ($x = y$) for $m$-atoms. Throughout this section, we assume the axioms of $\Q$ \cite{french2006}, where sub-quasi-sets are formed via the \textit{Axiom of Separation} using identity-free formulas $\varphi(x)$, and the \textit{Power Quasi-Set} $\mathcal{P}(X)$ exists for any quasi-set $X$.

\subsection{Quasi-Topological Spaces}

Let $X$ be a non-empty pure quasi-set (composed exclusively of $m$-atoms) with quasi-cardinality $\qc(X) = \kappa$. Standard boolean operations on sub-quasi-sets $U, V \subseteq X$ are well-defined in $\Q$ via the membership relation $\in$ and quasi-set abstraction $[ \cdot ,  \cdot ]$:

\begin{itemize}
\item \textit{Relative Complement:} $X \setminus U = [ x \in X \mid x \notin U ]$.
\item \textit{Intersection:} $U \cap V = [ x \in X \mid x \in U \land x \in V ]$.
\item \textit{Union:} For a classical index set $I$ (belonging to the classical ZFU part of $\Q$), $\bigcup_{i \in I} U_i = [ x \in X \mid \exists i \in I , (x \in U_i) ]$.
\end{itemize}

Note that in $\Q$, extensional equality $U = V$ between pure quasi-sets is defined syntactically as $\forall z (z \in U \leftrightarrow z \in V)$, which holds without requiring identity among the elements $z$ themselves \cite[Ch.~7]{french2006}.

\begin{definition}[Quasi-Topological Space]
Let $X$ be a pure quasi-set. A sub-quasi-set $\tau \subseteq \mathcal{P}(X)$ is called a \emph{quasi-topology} on $X$ if it satisfies:

\begin{enumerate}
\item $\emptyset \in \tau$ and $X \in \tau$;
\item If $U, V \in \tau$, then $U \cap V \in \tau$ (closure under finite intersections);
\item For any family ${U_i}_{i \in I} \subseteq \tau$ indexed by a classical set $I$, $\bigcup_{i \in I} U_i \in \tau$ (closure under arbitrary unions).
\end{enumerate}

The pair $(X, \tau)$ is called a \emph{quasi-topological space}. Elements of $\tau$ are called \emph{open sub-quasi-sets}, and a sub-quasi-set $F \subseteq X$ is called \emph{closed} if $X \setminus F \in \tau$.
\end{definition}

\subsection{Definition of $\tauqc$ and Quantum Clouds}

We now introduce the \textit{quasi-cofinite topology} by replacing the classical notion of a ``finite complement'' with that of a complement having \textit{finite quasi-cardinality}.

\begin{definition}[Quasi-Cofinite Topology]
Let $X$ be a pure quasi-set. The \emph{quasi-cofinite topology} on $X$, denoted $\tauqc$, is the sub-quasi-set of $\mathcal{P}(X)$ defined by:

\begin{equation}
\tauqc = [ U \in \mathcal{P}(X) \mid U = \emptyset \lor \qc(X \setminus U) < \aleph_0 ].
\end{equation}
\end{definition}

Because the condition ``$U = \emptyset \lor \qc(X \setminus U) < \aleph_0$'' is formulated strictly via membership and classical cardinal comparison in the ZFU part of $\Q$, $\tauqc$ is guaranteed to exist as a legitimate quasi-set by the Axiom of Separation applied to $\mathcal{P}(X)$.

\begin{proposition} 
\label{prop:quasitop}
For any pure quasi-set $X$, the pair $(X, \tauqc)$ is a quasi-topological space.
\end{proposition}
\begin{proof}
We verify the three axioms of a quasi-topological space without appealing to element-level identity:

\begin{enumerate}
\item \textit{Boundary sets:} $\emptyset \in \tauqc$ by definition. Moreover, $X \setminus X = \emptyset$, and by the axioms of quasi-cardinality, $\qc(\emptyset) = 0 < \aleph_0$; hence $X \in \tauqc$.
\item \textit{Finite intersections:} Let $U, V \in \tauqc$. If $U = \emptyset$ or $V = \emptyset$, then $U \cap V = \emptyset \in \tauqc$. Suppose $U \neq \emptyset$ and $V \neq \emptyset$, so that $\qc(X \setminus U) < \aleph_0$ and $\qc(X \setminus V) < \aleph_0$. By De Morgan's law in $\Q$,
$$
X \setminus (U \cap V) = (X \setminus U) \cup (X \setminus V).
$$
Using the subadditivity of quasi-cardinality \cite[p.~278]{french2006}, we obtain
$$
\qc(X \setminus (U \cap V)) \le \qc(X \setminus U) + \qc(X \setminus V) < \aleph_0,
$$
since the sum of two finite cardinals is finite. Thus $U \cap V \in \tauqc$.
\item \textit{Arbitrary unions:} Let ${U_i}_{i \in I} \subseteq \tauqc$ be indexed by a classical set $I$. If $U_i = \emptyset$ for all $i \in I$, then $\bigcup_{i \in I} U_i = \emptyset \in \tauqc$. Otherwise, there exists $i_0 \in I$ with $U_{i_0} \neq \emptyset$, so $\qc(X \setminus U_{i_0}) < \aleph_0$. Since $U_{i_0} \subseteq \bigcup_{i \in I} U_i$, taking complements yields $X \setminus \bigcup_{i \in I} U_i \subseteq X \setminus U_{i_0}$. By the monotonicity of quasi-cardinality,
$$
\qc\left(X \setminus \bigcup_{i \in I} U_i\right) \le \qc(X \setminus U_{i_0}) < \aleph_0.
$$
Hence $\bigcup_{i \in I} U_i \in \tauqc$.
\end{enumerate}
\end{proof}

\begin{corollary}[Characterization of Closed Sub-Quasi-Sets] 
\label{cor:closed}
A sub-quasi-set $F \subseteq X$ is closed in $(X, \tauqc)$ if and only if $F = X$ or $\qc(F) < \aleph_0$. In particular, the minimal non-empty closed sub-quasi-sets of $(X, \tauqc)$ are precisely the strong singletons $\ssing{x}$ ($\qc(\ssing{x}) = 1$).
\end{corollary}
\begin{proof}
Immediate from $X \setminus (X \setminus F) = F$, the definition of $\tauqc$, and the fact that $\qc(\ssing{x}) = 1$ is the smallest non-zero cardinal.
\end{proof}

We now formalize the notion of a quantum cloud as the open topological envelope of a quantum sub-system within $(X, \tauqc)$.

\begin{definition}[Quantum Cloud] 
\label{def:cloud}
Let $(X, \tauqc)$ be a quasi-cofinite topological space over an infinite pure quasi-set $X$ ($\qc(X) \ge \aleph_0$) of pairwise indiscernible $m$-atoms, and let $A \subseteq X$ be a non-empty sub-quasi-set. A \emph{quantum cloud} enveloping $A$ (or simply a \emph{cloud} of $A$) is any open neighborhood $U \in \tauqc$ such that $A \subseteq U$.
\end{definition}

\subsection{Failure of Hausdorff Separation and Hyperconnectedness}

Because $x \neq y$ is not well-formed for $m$-atoms in $\Q$, we formulate Hausdorff separation in terms of \textit{non-empty disjoint sub-quasi-sets} and their enveloping clouds.

\begin{definition}[Quasi-Hausdorff Space, $QT_2$]
\label{def:qt2}
A quasi-topological space $(X, \tau)$ is \emph{Quasi-Hausdorff} ($QT_2$) if for any two non-empty, disjoint sub-quasi-sets $A, B \subseteq X$ ($A \neq \emptyset$, $B \neq \emptyset$, and $A \cap B = \emptyset$), there exist open sub-quasi-sets $U, V \in \tau$ such that $A \subseteq U$, $B \subseteq V$, and $U \cap V = \emptyset$.
\end{definition}

Intuitively, $A$ and $B$ represent disjoint sub-systems or localized excitations---such as two disjoint strong singletons $\ssing{x}$ and $\ssing{y}$ drawn from the same homogeneous quantum field $X$, so that $A \cap B = \emptyset$ yet $A \equiv B$ by Weak Extensionality---while $U \supseteq A$ and $V \supseteq B$ are the quantum clouds enveloping them. Definition \ref{def:qt2} tests whether such excitations can be isolated inside mutually exclusive, non-overlapping clouds.

\begin{definition}[Quasi-Hyperconnectedness]
A quasi-topological space $(X, \tau)$ is \emph{quasi-hyperconnected} (or \emph{irreducible}) if $X \neq \emptyset$ and no two non-empty open sub-quasi-sets are disjoint; that is, for all $U, V \in \tau$,
\((U\ne \emptyset \land V\ne \emptyset )\implies U\cap V\ne \emptyset .\)
\end{definition}

\begin{theorem}[Non-Hausdorff Hyperconnectedness of $\tauqc$]
\label{thm:hyperconnected} 
Let $X$ be a pure quasi-set with $\qc(X) \ge \aleph_0$. Then $(X, \tauqc)$ is quasi-hyperconnected. Furthermore, for any two non-empty open sub-quasi-sets $U, V \in \tauqc$, their intersection $U \cap V$ is an infinite open sub-quasi-set satisfying $\qc(U \cap V) = \qc(X)$.
\end{theorem}
\begin{proof}
Let $U, V \in \tauqc$ be non-empty open sub-quasi-sets. By Proposition \ref{prop:quasitop}, $U \cap V \in \tauqc$. Suppose, toward a contradiction, that $U \cap V = \emptyset$. Taking complements in $X$ gives
\(X=X\setminus \emptyset =X\setminus (U\cap V)=(X\setminus U)\cup (X\setminus V).\)
Since $U, V \in \tauqc$ are non-empty, we have $\qc(X \setminus U) = n < \aleph_0$ and $\qc(X \setminus V) = m < \aleph_0$. By the subadditivity of quasi-cardinality,
   $$ \qc(X) \le \qc(X \setminus U) + \qc(X \setminus V) = n + m < \aleph_0$$,
\noindent contradicting $\qc(X) \ge \aleph_0$. Therefore, $U \cap V \neq \emptyset$, establishing that $(X, \tauqc)$ is quasi-hyperconnected.
Moreover, since $U \cap V \in \tauqc$ is non-empty, its complement $X \setminus (U \cap V)$ has finite quasi-cardinality $k < \aleph_0$. Because $X = (U \cap V) \cup (X \setminus (U \cap V))$ is a disjoint union, quasi-cardinal arithmetic yields $\qc(X) = \qc(U \cap V) + k$. Since $\qc(X) \ge \aleph_0$ and $k$ is finite, classical cardinal arithmetic implies $\qc(U \cap V) = \qc(X)$.
\end{proof}

\begin{corollary}[Inseparability of Quantum Clouds]
\label{cor:failureqt2}
If $\qc(X) \ge \aleph_0$, then $(X, \tauqc)$ is not Quasi-Hausdorff ($QT_2$). In particular, if $A, B \subseteq X$ are non-empty disjoint excitations of the same field $X$ (such as two disjoint strong singletons $\ssing{x}$ and $\ssing{y}$ with $A \equiv B$), any quantum clouds $U \supseteq A$ and $V \supseteq B$ necessarily intersect across an infinite sub-cloud ($\qc(U \cap V) = \qc(X)$).
\end{corollary}
\begin{proof}
Since $\qc(X) \ge \aleph_0$, there exist non-empty disjoint sub-quasi-sets $A, B \subseteq X$ (e.g., separating a strong singleton $A = \ssing{x}$ with $\qc(A) = 1$ and taking $B = X \setminus A$, or a second disjoint strong singleton $B = \ssing{y} \subseteq X \setminus A$). If $U, V \in \tauqc$ are clouds with $A \subseteq U$ and $B \subseteq V$, then $U \neq \emptyset$ and $V \neq \emptyset$. By Theorem \ref{thm:hyperconnected}, $\qc(U \cap V) = \qc(X) \ge \aleph_0$, so $U \cap V \neq \emptyset$ and $(X, \tauqc)$ fails Definition \ref{def:qt2}.
\end{proof}

\subsection{Asymmetric Separation: Non-$T_0$ Micro-Level vs. Quasi-$T_1$ Aggregates} 

Unlike the trivial indiscrete quasi-topology $[\emptyset, X]$, the space $(X, \tauqc)$ retains a rich separation profile that distinguishes between individual indiscernible $m$-atoms and disjoint finite aggregates.

\begin{proposition}[Quasi-$T_1$ for Disjoint Finite Sub-Quasi-Sets]
\label{prop:quasit1}
Let $X$ be a pure quasi-set with $\qc(X) \ge \aleph_0$. For any two non-empty, disjoint \emph{finite} sub-quasi-sets $A, B \subseteq X$ ($\qc(A) < \aleph_0$ and $\qc(B) < \aleph_0$), there exist clouds $U, V \in \tauqc$ enveloping $A$ and $B$ respectively such that $B \cap U = \emptyset$ and $A \cap V = \emptyset$.
\end{proposition}
\begin{proof}
Set $U = X \setminus B$ and $V = X \setminus A$. Since $\qc(X \setminus U) = \qc(B) < \aleph_0$ and $\qc(X \setminus V) = \qc(A) < \aleph_0$, both $U$ and $V$ belong to $\tauqc$. Because $A \cap B = \emptyset$, we have $A \subseteq U$ and $B \subseteq V$, while $B \cap U = \emptyset$ and $A \cap V = \emptyset$ hold by construction.
\end{proof}

\begin{remark}[Strict Failure of $T_0$ for Indiscernible $m$-Atoms]
While Proposition \ref{prop:quasit1} establishes a Quasi-$T_1$ property for \emph{disjoint finite sub-quasi-sets} $A$ and $B$, the space $(X, \tauqc)$ remains strictly \textit{non-$T_0$} at the level of individual indiscernible $m$-atoms. In $\Q$, if two $m$-atoms satisfy $x \equiv y$, then by the Indiscernibility Axiom, any identity-free formula $\varphi(z)$ defining a sub-quasi-set $U \in \tauqc$ holds for $x$ if and only if it holds for $y$. Thus, no open sub-quasi-set can contain $x$ without also containing $y$, and their strong singletons remain indiscernible ($\ssing{x} \equiv \ssing{y}$). Consequently, $(X, \tauqc)$ simultaneously violates $T_0$ (preserving quantum non-individuality at the micro-level) and violates $QT_2$ (preserving holistic overlap between enveloping clouds $U$ and $V$), while allowing finite closed excitations to be asymmetrically distinguished via Proposition \ref{prop:quasit1}.
\end{remark}

\section{Quantum Clouds, Finite Excitations, and Point-Free Perspectives}
\label{sec:interpretation}
\subsection{Open Clouds vs. Finite Closed Excitations}

The mathematical duality of $(X, \tauqc)$ resolves a central conceptual puzzle in the metaphysics of quantum mechanics: how to reconcile the \textit{holistic, overlapping continuity} of quantum states with the \textit{discrete, countable character} of experimental detection events, without smuggling classical particle identity back into the ontology.

\begin{enumerate}
\item \textit{Open neighbourhoods as Inseparable Quantum Clouds:} When two excitations $A$ and $B$ belong to the same homogeneous quantum field $X$ (such as two disjoint strong singletons $\ssing{x}$ and $\ssing{y}$ with $A \cap B = \emptyset$ yet $A \equiv B$), they remain ontologically indistinguishable. By Definition \ref{def:cloud} and Corollary \ref{cor:failureqt2}, any open clouds $U \supseteq A$ and $V \supseteq B$ enveloping these excitations must intersect across an infinite sub-quasi-set ($\qc(U \cap V) = \qc(X)$). This provides an exact topological representation of the non-vanishing interference cross-term $2\RePart(\psi_1^*\psi_2)$ in a superposition $\psi = \psi_1 + \psi_2$: the clouds cannot be partitioned into disjoint open neighbourhoods, and any apparent separation into independent classical subsystems is merely an approximation valid \emph{FAPP} \cite{bell1990}.
\item \textit{Closed Sub-Quasi-Sets as Finite Excitations (Quanta):} By Corollary \ref{cor:closed}, proper closed sub-quasi-sets $F \subseteq X$ are characterized by finite quasi-cardinality ($\qc(F) = n < \aleph_0$). When a measurement apparatus registers $n$ localized clicks or excites $n$ quanta out of a continuous field, we observe a finite aggregate devoid of individual labels. In $(X, \tauqc)$, these $n$ quanta correspond to a closed sub-quasi-set $F$, with single-quantum detections represented by strong singletons $\ssing{x}$ of quasi-cardinality $1$ \cite{krausewajch2025}. Crucially, removing or detecting a finite closed set $F$ leaves behind the open cloud $U = X \setminus F \in \tauqc$, which remains infinite and quasi-hyperconnected. Extracting a finite number of particles neither depletes nor fractures the underlying quantum field.
\end{enumerate}

\subsection{Connections to Algebraic Geometry and Point-Free Topology}

Our construction connects naturally with two established mathematical traditions in which Hausdorff separation is deliberately abandoned:

\begin{itemize}
\item \textit{Irreducibility and the Zariski Topology:} In algebraic geometry, the \textit{Zariski topology} on the affine line $\mathbb{A}^1$ defines closed sets as zero-loci of polynomials, which are finite \cite{hartshorne1977}. Thus, the Zariski topology on $\mathbb{A}^1$ coincides with the cofinite topology, and spaces in which no two non-empty open sets are disjoint are termed \emph{irreducible}. Lifting this structure into $\Q$ imports geometric irreducibility into quantum ontology: a quantum system is topologically irreducible because its state space cannot be decomposed into two proper closed sub-systems ($X \neq F_1 \cup F_2$ for proper closed $F_1, F_2$).
\item \textit{Point-Free Topology (Locales):} Classical topology begins with identifiable points and constructs open sets out of them, whereas \textit{point-free topology} (the theory of frames and locales) takes the lattice of open regions as primitive \cite{johnstone1982}. Quasi-topological spaces over pure quasi-sets occupy a middle ground between point-set and point-free topology. Because $m$-atoms lack identity, individual points cannot be isolated via identity-based singletons ${x}$; instead, strong singletons $\ssing{x}$ act as minimal closed excitations while open clouds function like primitive regions whose overlaps and finite boundaries are tracked purely through membership and quasi-cardinality.
\end{itemize}
\section{Concluding Remarks and Future Directions}
\label{sec:conclusion}
We have argued that a faithful topological account of quantum non-individuality and non-locality requires moving below the Hausdorff ($T_2$) separation threshold. By constructing the \textit{quasi-cofinite topology $\tauqc$} natively within Quasi-Set Theory ($\Q$), we obtained a framework that simultaneously captures non-$T_0$ indiscernibility at the level of $m$-atoms and non-$T_2$ hyperconnectedness at the level of overlapping quantum clouds enveloping field excitations, while representing countable, identity-free detection events as finite closed sub-quasi-sets built from strong singletons.
This sketch opens several avenues for future investigation:
\begin{enumerate}
\item \textit{Fock Spaces and Quantum Field Theory (QFT):} Mapping the $n$-particle sectors of a Fock space $\mathcal{F} = \bigoplus_{n=0}^{\infty} \mathcal{H}^{\otimes n}$ onto closed sub-quasi-sets of quasi-cardinality $n$ within a hyperconnected field substrate could provide a rigorous quasi-set-theoretic semantics for QFT without particle labels \cite[Ch.~9]{french2006}.
\item \textit{Sober and Spectral Quasi-Topologies:} Exploring \emph{sober} non-$T_2$ quasi-topologies (where every irreducible closed sub-quasi-set is the closure of a strong singleton of quasi-cardinality $1$) would connect quasi-set topology to Stone duality and topos-theoretic foundations of quantum mechanics.
\item \textit{Continuous Dynamics and Decoherence:} Defining continuous maps $f: (X, \tauqc) \to (Y, \tauqc)$ via identity-free functional relations in $\Q$ will allow unitary evolution and \emph{FAPP} decoherence to be modeled as topological transitions between hyperconnected clouds and finite closed excitations.
\end{enumerate}

\end{document}